%% file: paper1_estimation.tex
\documentclass[12pt]{article}

\usepackage[margin=1in]{geometry}
\usepackage{amsmath,amssymb,amsthm}
\usepackage{bm}
\usepackage{graphicx}
\usepackage{booktabs}
\usepackage{caption}
\usepackage{subcaption}
\usepackage[round]{natbib}
\usepackage{enumitem}
\usepackage{setspace}
\usepackage{xurl}
\usepackage[colorlinks=true, linkcolor=blue, citecolor=blue, urlcolor=blue]{hyperref}

\newtheorem{theorem}{Theorem}

\theoremstyle{definition}

\theoremstyle{remark}

\newcommand{\E}{\mathbb{E}}
\newcommand{\Prob}{\mathbb{P}}

\newcommand{\thetakl}{\theta_{k,l}}
\newcommand{\Fkl}{F_{k,l}}
\newcommand{\tkl}{t_{k,l}}
\newcommand{\ybar}{\bar{y}}
\newcommand{\dbar}{\bar{d}}

\title{Methods For Improved RDS Estimation}

\author{%
  Ian E.\ Fellows$^{a,b,}$\thanks{\texttt{ian@fellstat.com}}\\[1.5ex]
  {\normalsize $^{a}$Fellows Statistics, San Diego, CA;}\\
  {\normalsize $^{b}$Division of Global HIV \& TB,}\\
  {\normalsize U.S.\ Centers for Disease Control and Prevention, Atlanta, GA}
}

\date{\today}

\begin{document}

\maketitle

\begin{abstract}
Respondent-driven sampling (RDS) is a link-tracing design used to
study hard-to-reach populations such as people who inject drugs,
women engaged in commercial sex, migrants and men who have sex with men, and it is often the
only design that can be fielded in such populations at all. This
paper develops methods that improve the popular RDS successive sampling (SS) and homophily configuration graph (HCG) estimators. We
replace the Monte Carlo computation at the core of the SS estimator with a deterministic quadrature and a damped fixed
point, making the estimator fast, reproducible and stable at any
sampling fraction. We develop a reversible flow parameterization of
the HCG estimator that improves its
stability and reliability; on an adversarial panel of real networks
it is the only estimator that remains close to unbiased across
recruitment conditions and sampling fractions. We extend both
estimators to seeds with declared selection probabilities, so that
designs with non-convenience seeds, such as starfish sampling or
seeding from an earlier survey, contribute design information rather
than bias, with a measurable precision return.
Finally, we provide open-source, user-friendly software that implements
these methods.
\end{abstract}


\section{Introduction}

Those most in need of assistance and understanding are also those that are most
likely to remain uncounted and invisible. The goal of research in hard-to-reach populations, which we define as populations
for which we lack an accessible sampling frame, is to develop methods
that can access and provide information about the population in a statistically defensible way.
Hard-to-reach populations can include people who inject drugs,
women engaged in commercial sex, migrants and men who have sex with men. By understanding these populations, we are
better able to provide them critical services to improve their health. What is more, the benefits of
statistical insight into these populations extend to the general population. High-risk populations and their
sexual partners account for about half of new adult HIV infections worldwide \citep{korenromp2024}, so accurate
estimates for them also inform HIV prevention and treatment for the population as a whole.

Respondent-Driven Sampling (RDS) has been a critical tool used in accessing and sampling hard-to-reach
populations \citep{heckathorn1997,malekinejad2008, gile2010assessment}. RDS is a link-tracing design that begins with a convenience sample of ``seeds,'' who are
then asked to recruit from among their social contacts. When their contacts are sampled they are in turn asked
to recruit additional people. Sampling continues until the target sample size is reached, and investigators
often also monitor whether the composition of the sample has stabilized across waves.

RDS is one of the only sampling methodologies that is implementable in hard-to-reach populations.
Its success comes from piggybacking off the trust between members of the potentially marginalized
population. An individual that would not trust an outside researcher approaching them is often much more receptive
to a friend asking them to participate \citep{heckathorncameron2017}.

As such, RDS is a popular method with an active methodological research community behind it
\citep[see, e.g.,][]{gile2018}.
This is evidenced by the volume of research papers written about RDS studies and methodology.
In the period of January 1 2025 to August 6 2026, Google Scholar reported 3,110 research papers
using the phrase ``Respondent Driven Sampling.'' OpenAlex reported 1,484 using the phrase in that same period.

  For all its practical success, estimation from an RDS sample is a
  significant challenge. The seeds are a convenience sample, recruitment follows
  social ties the researcher never observes, and no participant's inclusion
  probability is known. The estimators in wide use manage this through
  models of the recruitment process: the Markov chain estimators of
  \citet{salganikheckathorn2004} and \citet{volzheckathorn2008}, valid
  when the sample is a small fraction of the population; the successive
  sampling (SS) estimator of \citet{gile2011}, which extends design-based estimation to substantial sampling fractions under a
  configuration model; and the homophily configuration graph (HCG)
  estimator of \citet{fellows2019}, which models homophily and
  differential recruitment activity directly. 
  
  This paper aims to address issues of computation and fit in the SS and HCG
  estimators. The SS estimator computes its inclusion
  probabilities by Monte Carlo inside a fixed-point iteration. It therefore returns different weights on the same data and can cycle without
  converging. The HCG estimator fits transition probabilities that need
  not agree with the balance of ties between groups, and a
  normalization absorbs the disagreement into the estimated proportions.
  All RDS estimators also treat the seeds as a convenience sample,
  which leaves no way to use seeds drawn with known selection
  probabilities.

  This paper aims to develop methods that improve estimation at each of these
  points, implemented in an R package accompanying the paper.
  In Section~\ref{sec:background}, we provide background on RDS,
  establish notation and review the existing estimators. In
  Section~\ref{sec:ss}, we replace the Monte Carlo
  computation at the core of the SS estimator with a deterministic
  quadrature and a damped fixed point, making the estimator fast,
  reproducible and stable across the sampling fraction range. In
  Section~\ref{sec:hcg}, we develop a reversible flow parameterization
  for the HCG estimator, improving the stability and reliability of the
  estimator developed by \citet{fellows2019}. In
  Section~\ref{sec:seeds}, we extend both estimators to seeds with
  declared selection probabilities, so that innovative designs such as
  starfish sampling \citep{raymond2019starfish} and seeding from earlier
  surveys \citep{middleton2022, rudolph2024} can be more readily
  explored and utilized. In Section~\ref{sec:discussion}, we summarize
  the results and discuss
  the assumptions that these methods do not model.

\section{Background}
\label{sec:background}

Consider a population of $N$ individuals partitioned into $m$ groups by a categorical
variable of interest. Let $g_k$ be the set of individuals in group $k$, let
$N_k = \lvert g_k \rvert$ be the size of that group, and let $\ybar_k = N_k / N$ be the
population proportion that we wish to estimate. Individuals are connected to others
in a social network. For RDS, there is an edge between individual $i$ and $j$ if they
could potentially recruit each other given the opportunity. The number of connections
to individual $i$ is known as their degree ($d_i$), and they have group membership
 $y_i \in \{1, \ldots, m\}$. An RDS dataset records, for each of the $n$
sampled subjects, their group membership, their reported degree, who recruited them,
and the order in which they entered the sample. We collect the subjects who entered as
seeds in the set $\mathcal{S}$ and the recruited subjects in the set $\mathcal{R}$, and
we write $n_k^-$ for the number of recruits belonging to group $k$.

Because the seeds are explicitly a convenience sample, we present every estimator in its seed-excluded form, in which sums run over the recruits $\mathcal{R}$ and seed subjects
contribute only through the recruitments they made. The standard versions of these estimators
generally include seeds in their computation, but this generally make little difference as
seeds are a small proportion of the total population and including them has little theoretical
justification given they are a convenience draw from the population. The handling of seeds, including
designs under which the seeds provide usable statistical information, is taken up in
Section~\ref{sec:seeds}.

The simplest estimator of $\ybar_k$ is the sample proportion
$$
\hat y^{\mathrm{M}}_k = \frac{1}{\lvert \mathcal{R} \rvert}
  \sum_{i \in \mathcal{R}} I(y_i = k),
$$
where $I$ is the indicator function. The original RDS paper argued that, because
recruitment chains mix as they grow, the composition of the sample stabilizes over
successive waves and the sample proportion may be taken as representative of the
population \citep{heckathorn1997}. Subsequent estimators treat the sampling design
explicitly, and their justification begins with an idealization of the recruitment
process as a Markov chain \citep{salganikheckathorn2004, volzheckathorn2008}. The
idealization assumes that:
\begin{enumerate}
  \item seeds are selected with probability proportional to degree, or alternately that
  the recruitment chains are long enough to reach a stable equilibrium;
  \item each subject recruits a single individual chosen uniformly at random from
        among their contacts;
  \item sampling proceeds with replacement; and
  \item the network consists of a single connected component.
\end{enumerate}
Under these assumptions sampling is a random walk over the social network. At the
equilibrium of this walk every edge is equally likely to have just been traversed, and
consequently each individual is sampled with probability proportional to their degree
\citep{volzheckathorn2008}.

Each of these assumptions is questionable. Seeds are in practice a convenience sample
rather than a draw from the equilibrium distribution, and the chains observed in real
studies may be far too short for the influence of the seeds to fade
\citep{goelsalganik2009}. Sampling with replacement is also unrealistic. Subjects do not re-enter an RDS sample, and under a true with-replacement walk a recruit would
frequently select their own recruiter. \citet{lee2012} addressed the latter concern by
considering the non-backtracking random walk, which excludes the recruiter from the
recruit's selection, and showed that its equilibrium distribution is the same as that
of the simple random walk. Any estimator justified at the equilibrium of one is thus equally justified under the other. The remaining gap between a non-backtracking walk
and the branching, self-avoiding process of an actual RDS study can be small, and
bounding results are available for some network classes \citep{barash2016}.

The Salganik-Heckathorn (SH) estimator, also referred to as RDS-I, improves upon the
sample proportion by accounting for the fact that better connected individuals are more
likely to be sampled \citep{salganikheckathorn2004}. Let $\thetakl$ be the probability
that a randomly chosen edge emanating from a member of group $k$ leads to a member of
group $l$. Counting the expected ties between two groups in both directions gives the
relation $N_1 \dbar_1 \theta_{1,2} = N_2 \dbar_2 \theta_{2,1}$, where $\dbar_k$ is the
mean degree of group $k$. This relation holds for any network with undirected ties, and
in the two-group case it may be solved for the proportions:
$$
\ybar_2 = \frac{\theta_{1,2}\, \dbar_1}{\theta_{1,2}\, \dbar_1 + \theta_{2,1}\, \dbar_2}.
$$
Under the Markov assumptions, the proportion of recruitments by members of group $k$ that bring in a member of group $l$, which we write $\hat\theta^{\mathrm{raw}}_{k,l}$, estimates $\thetakl$,
and the harmonic mean of the recruit degrees,
$$
\hat d_k = \frac{n_k^-}{\sum_{i \in \mathcal{R} \cap g_k} 1/d_i},
$$
estimates $\dbar_k$, since sampling proportional to degree is undone by inverse degree
weighting. Substituting these estimates into the display above yields
$\hat y^{\mathrm{SH}}$. The generalization beyond two groups, and the balance identity
that underlies it, are developed in Section~\ref{sec:hcg}.
\citet{heckathorn2007} extended the estimator to outcomes with more than two groups and
proposed a data-smoothed variant, RDS-I DS. The tie counting relation above generalizes
to $N_k \dbar_k \thetakl = N_l \dbar_l \theta_{l,k}$ for every pair of groups: the flow
of ties between two groups is the same in both directions. The estimated transitions
obey no such constraint, and data smoothing imposes it by averaging. At the equilibrium
of the walk the stationary distribution of the group chain is the share of edge ends
belonging to each group, so the stationary distribution $\hat q$ of the estimated
chain estimates that share. It is obtained by solving the linear system
$$
\hat q^\top \hat\theta^{\mathrm{raw}} = \hat q^\top,
\qquad \sum_k \hat q_k = 1,
$$
that is, $\hat q$ is the left eigenvector of $\hat\theta^{\mathrm{raw}}$ with unit
eigenvalue, normalized to sum to one. Then
$$
\hat F_{k,l} = \hat q_k\, \hat\theta^{\mathrm{raw}}_{k,l}
$$
estimates the share of edge ends that belong to group $k$ and lead to group $l$. The
smoothed transition probabilities average this ``flow'' with its transpose and renormalize
the rows:
$$
\hat F^{\mathrm{DS}} = \tfrac{1}{2}\left(\hat F + \hat F^{\top}\right),
\qquad
\hat\theta^{\mathrm{DS}}_{k,l} =
  \frac{\hat F^{\mathrm{DS}}_{k,l}}{\sum_{j} \hat F^{\mathrm{DS}}_{k,j}}.
$$
Because $\hat F^{\mathrm{DS}}$ is symmetric, the smoothed chain is reversible and its
stationary distribution requires no second eigenproblem, since it is proportional to the row
sums of the symmetrized flow,
$$
\hat q^{\mathrm{DS}}_k = \frac{\sum_l \hat F^{\mathrm{DS}}_{k,l}}
                              {\sum_{j} \sum_l \hat F^{\mathrm{DS}}_{j,l}}.
$$
The data-smoothed estimator converts these edge end shares to population shares by
dividing out the estimated mean degrees and normalizing:
$$
\hat y^{\mathrm{DS}}_k =
  \frac{\hat q^{\mathrm{DS}}_k / \hat d_k}{\sum_l \hat q^{\mathrm{DS}}_l / \hat d_l}.
$$
With two groups the smoothing does nothing and $\hat y^{\mathrm{DS}} =
\hat y^{\mathrm{SH}}$, because every two-state chain satisfies
$\hat q_1 \hat\theta^{\mathrm{raw}}_{1,2} = \hat q_2 \hat\theta^{\mathrm{raw}}_{2,1}$
exactly; with three or more groups the smoothing moves the transition estimates toward
the symmetry that the population quantities obey. We return to this construction in
Section~\ref{sec:hcg}, where a maximum likelihood estimator reaches the same constraint
by maximizing rather than averaging.

\citet{volzheckathorn2008} observed that the equilibrium of the walk supports a more
direct construction. In design-based estimation, a sample drawn with known inclusion
probabilities $\pi_i$ is weighted by the reciprocals $1/\pi_i$. The Horvitz-Thompson
estimator uses these weights to estimate totals \citep{horvitzthompson1952}, and the
Hajek estimator forms a mean as the ratio of two such totals \citep{hajek1971}. Taking
$\pi_i \propto d_i$ gives the Volz-Heckathorn (VH) estimator, also referred to as
RDS-II:
$$
\hat y^{\mathrm{VH}}_k =
  \frac{\sum_{i \in \mathcal{R}} I(y_i = k)/d_i}{\sum_{i \in \mathcal{R}} 1/d_i}.
$$
No estimate of $\theta$ is required. Every weighting estimator in this paper takes this
ratio form, with the methods differing only in the inclusion probabilities they
construct.

Both SH and VH rest on with-replacement reasoning, and both degrade as the sample
becomes an appreciable fraction of the population. Once a substantial share of a group
has been recruited, the pool of its remaining members is depleted, and the equilibrium
argument no longer describes the sampling. The two estimators that follow address this depletion directly but require an explicit network model and a known population size $N$. Where $N$ is unknown it must be estimated, a substantial problem in its own
right \citep{handcock2014popsize, crawford2018size}.

A configuration graph is the random network formed by giving each individual a number
of edge ends equal to their degree and pairing the edge ends completely at random
\citep{molloyreed1995}. \citet{gile2011} found that if the underlying network is a
configuration graph, then RDS sampling reduces to successive sampling, in which units are drawn
one at a time, without replacement, with probability proportional to degree. Gile's
successive sampling (SS) estimator is the Hajek estimator whose inclusion probabilities
are those of this process, computed from $N$ and the sampled degrees. It extends VH
into the large sampling fraction regime. As $n/N \to 0$ the successive sampling
inclusion probabilities become proportional to degree and SS reduces to VH, while at
appreciable fractions it corrects for the depletion that VH does not account for. Gile's estimator
obtains the inclusion probabilities by Monte Carlo simulation of the successive
sampling process; Section~\ref{sec:ss} examines that computation and replaces it with a
deterministic one.

The configuration graph pairs edge ends at random, so it cannot represent homophily,
the tendency for individuals to connect to others similar to themselves
\citep{newman2003}. \citet{fellows2019} extended the configuration graph to the
homophily configuration graph (HCG), in which each edge end is first assigned an alter
group according to the mixing probabilities $\thetakl$ and edge ends are then paired at
random within those assignments. The HCG estimator is the maximum likelihood estimator
of the group proportions under this model, and it extends SH in the same way that SS extends VH, reducing to SH in the small sampling fraction limit and accounting for depletion at appreciable fractions. Simulations in that paper showed the estimator to
be robust to biased seed selection and to differential recruitment activity under the
HCG model, conditions under which the other estimators develop substantial biases.
Section~\ref{sec:hcg} presents the model and its likelihood in full, and improves the
estimation of both of its components.

\section{Successive Sampling}
\label{sec:ss}

\citet{gile2011} developed the successive sampling estimator from the configuration
graph model of Section~\ref{sec:background}. In a configuration graph the pairing of
edge ends is completely random, so the graph may be generated edge by edge as the sampling proceeds. When a recruitment follows a random unused edge end, that end is
equally likely to be matched to any other unused edge end in the population, and it
reaches a particular unsampled individual with probability proportional to the number
of edge ends that individual holds. Taken over the distribution of configuration
graphs with the given degrees, the self-avoiding recruitment walk is therefore exactly successive sampling \citep{gile2011}, in which draws are made from the population one at a
time, without replacement, with probability proportional to degree,
$$
\Prob\left(\text{$i$ drawn next}\right) =
  \frac{d_i}{\sum_{j\ \mathrm{undrawn}} d_j}.
$$
In keeping with the convention of Section~\ref{sec:background}, we treat the recruits
as the successive sampling draws.

The inclusion probability of an individual under this design depends on the individual
only through their degree, so it is natural to work with degree classes. Let
$\mathcal{D}$ be the set of observed degree values, let $K_d$ be the number of
population members with degree $d$, and let $n_d$ be the number of draws with degree
$d$. We write $\pi_d$ for the probability that a given member of degree class $d$ is
included among the draws. The successive sampling estimator is the Hajek estimator
built from these probabilities:
$$
\hat y^{\mathrm{SS}}_k =
  \frac{\sum_{i \in \mathcal{R}} I(y_i = k)/\pi_{d_i}}
       {\sum_{i \in \mathcal{R}} 1/\pi_{d_i}}.
$$

The probabilities are determined by the number of draws and by the population degree
composition $K = (K_d)_{d \in \mathcal{D}}$, and we write $\pi_d(K)$ when this
dependence matters. The difficulty is that $K$ is not observed. The sample overrepresents high-degree individuals, so the sample degree composition will not
serve, and the composition must instead be estimated with the very weights that the
probabilities produce. \citet{gile2011} resolves this circularity by alternating
between the two quantities. As implemented in the RDS package \citep{rdspackage}, the
procedure is:
\begin{enumerate}
  \item Initialize the inclusion probabilities proportional to degree,
        $\hat\pi_d \propto d$, scaled so that the weights $1/\hat\pi_d$ of the draws
        sum to $N$.
  \item Convert the current probabilities into population degree counts through the
        weighted sample composition:
        $$
        \hat K_d = N\, \frac{n_d/\hat\pi_d}{\sum_{d'}\, n_{d'}/\hat\pi_{d'}}.
        $$
  \item Estimate the inclusion probabilities of the successive sampling design on the
        population $\hat K$ by Monte Carlo, following \citet{fattorini2006}: simulate
        $J$ samples from $\hat K$, and set
        $$
        \hat\pi_d = \frac{U_d + 1}{J \hat K_d + 1},
        $$
        where $U_d$ is the total number of times members of class $d$ were drawn
        across the $J$ simulated samples.
  \item Repeat steps 2 and 3 a fixed number of times and return the final
        probabilities.
\end{enumerate}
The iteration seeks probabilities and degree counts that are consistent with one
another, but no convergence criterion is applied, and the iteration count and the number
of simulated samples are fixed constants. \citet{gile2011} recommends at least
$J = 2000$ simulated samples with three iterations; the implementation in the RDS
package uses $J = 500$ and five iterations by default \citep{rdspackage}. When the
sampling fraction is small the
successive sampling probabilities approach proportionality to degree and $\hat{y}^{SS} \to \hat{y}^{VH}$.

\subsection{Issues with Successive Sampling}

The successive sampling estimator is a categorical improvement on VH. It is the design-correct treatment of depletion. As the sampling fraction grows, VH develops
biases that reach a substantial share of the estimand while SS remains near the truth,
a comparison quantified in Section~\ref{sec:ss-sims}. The iterative procedure also
usually behaves well. In populations whose degree classes are each held by many
individuals the alternation converges almost immediately. In the control column of
Table~\ref{tab:ss-iteration-trace} the estimate is stable to three decimals from the
first iteration, within half a percent of the truth, which is consistent with
\citet{gile2011}, who reports good results at three iterations.

The difficulties appear when the degree distribution has heavy tails or wide gaps, so
that many degree classes hold only one or a few members. Table~\ref{tab:ss-iteration-trace}
traces the estimate of the population mean degree against the iteration count on one
sample from each of four populations of size $N = 2000$, drawn by successive sampling
at fraction $n/N$ and given as input to the procedure with the Monte Carlo stream held fixed, so
that the only thing varying between rows is the iteration count. The four populations are sparse low, in which 65 percent of individuals have degree one and the rest are
spread uniformly over degrees up to $N/2$, leaving hundreds of classes with one or two
members; bimodal extreme, in which 70 percent have degree one and the rest degrees
between 180 and 220, so that the high mass holds nearly all edge ends; a two-point
population with 65 percent at degrees one to two and the rest at degrees 28 to 32; and
a Poisson control with degrees $1 + \mathrm{Poisson}(5)$, whose classes are adjacent
and well populated.

\input{tables/tab_3_1_iteration_trace}

On the gapped populations the iteration does not converge at all. It falls into a
period-two cycle. On the sparse low population the estimate alternates between roughly
$14.9$ (iteration 5) and $288.7$ (iteration 6) against a truth of $178.3$, and on the bimodal population between
$7.5$ (iteration 5) and $115.8$ (iteration 6) against a truth of $63.5$. Neither phase is correct, the low phase
understating the truth by about 90 percent and the high phase overstating it by 60 to
80 percent. The two-point population shows the same structure more mildly, alternating
between roughly $8.6$ (iteration 5) and $14.5$ (iteration 6) around a truth of $11.5$. Because the routine runs a
fixed number of iterations with no convergence test, the reported answer is determined
by the parity of the iteration count, and the RDS R package default of five ends on the low phase, understating the mean degree by 92 percent on the sparse low population and by 88 percent on the bimodal one.

This failure is detectable without knowing the truth. Under any without-replacement
design with a fixed number of draws, the inclusion probabilities sum over the
population to the number of draws, so
$$
\sum_{d \in \mathcal{D}} K_d\, \pi_d = \lvert \mathcal{R} \rvert,
$$
and any mutually consistent pair $(\hat K, \hat\pi)$ satisfies
$\sum_d \hat K_d \hat\pi_d / \lvert \mathcal{R} \rvert = 1$ exactly. On the control
population the procedure's output satisfies the identity to three decimals ($1.0003$).
On the three cycling populations the ratio is $0.062$, $0.071$ and $0.632$; the
returned probabilities describe a design that would draw a small fraction of the
sample actually in hand. A pair like this is far from any solution of the estimating
equation; it records where the oscillation happened to be interrupted.

\begin{figure}[ht]
\centering
\includegraphics{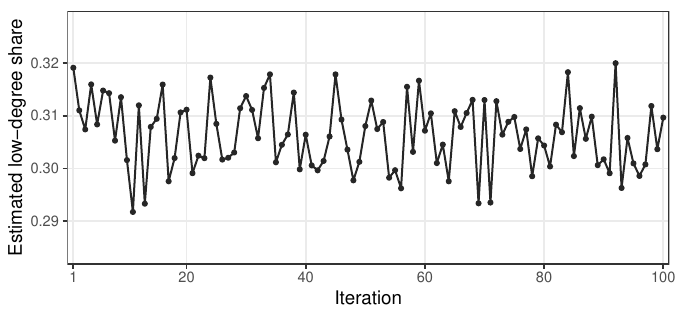}
\caption{The Gile--MC estimate of the low-degree share as a function of
the iteration count, on one sample with the Monte Carlo stream held
fixed. The population has Pareto $\alpha = 0.7$ degrees and is sampled at
$n/N = 0.05$. The low-degree share is the population share with degree at
most 5, the first tertile of the population degree distribution. Over
iterations 10 to 100 the estimate has mean $0.306$ and range $[0.292,
0.320]$.}
\label{fig:ss-noise-floor}
\end{figure}

The second difficulty is present even where the alternation converges.
Figure~\ref{fig:ss-noise-floor} traces the estimated low-degree share on one fixed
sample from a Pareto $\alpha = 0.7$ population, in which nearly every observed degree
is its own class, at a sampling fraction of $0.05$. Over iterations 10 through 100 the estimate wanders over
the range $[0.292, 0.320]$ with no tendency to narrow. The reason is that each
iteration replaces the previous inclusion probabilities with estimates carrying a
fresh draw of simulation noise. Running more iterations re-draws the noise rather than averaging it. The wobble is thus a floor, reducible only by increasing the number
of simulated samples per iteration, at rate $J^{-1/2}$. In this example the wobble is nearly 10\%
of the target quantity.  A practical consequence is
that the procedure is not deterministic. Two analysts running the algorithm on identical
data will obtain different sample weights.

Neither difficulty is a defect of the estimand. The estimating equation of
Section~\ref{sec:ss} has a well-defined solution, and the difficulties belong
entirely to the computation.

\subsection{Deterministic Inclusion Probability Calculation}
\label{sec:ss-inclusion}

The Monte Carlo computation can be replaced outright. The replacement is based on a classical equivalence between successive sampling and order sampling with exponential
ranking variables \citep{rosen1997order, rosen1997pps, efraimidis2006}, which
replaces a sequential, history dependent process with $N$ independent random
variables, and independence is what makes the inclusion probabilities
computable.

\begin{theorem}[Inclusion probabilities under successive sampling]
\label{thm:ss-inclusion}
Let a population consist of $K_d$ units of degree $d$ for each $d$ in a finite
set $\mathcal{D}$ of positive degrees, and let $\lvert \mathcal{R} \rvert$
units be drawn by successive sampling, each draw selecting one of the units
not yet drawn with probability proportional to degree. For $t \ge 0$ let
$G_{d'}(t) = 1 - e^{-d' t}$, and let
$$
A_{-d}(t) = \mathrm{Binom}\big(K_d - 1,\; G_d(t)\big)
  \;+\; \sum_{d' \ne d} \mathrm{Binom}\big(K_{d'},\; G_{d'}(t)\big)
$$
be a sum of independent binomial variables. Then the probability that a given
unit of degree $d$ is among the $\lvert \mathcal{R} \rvert$ drawn is
\begin{equation}
\pi_d \;=\; \int_0^\infty d\, e^{-d t}\;
  \Prob\big(A_{-d}(t) \le \lvert \mathcal{R} \rvert - 1\big)\; dt.
\label{eq:ss-inclusion}
\end{equation}
\end{theorem}

\begin{proof}
Assign to each population unit $i$ an independent exponential key with rate
equal to its degree, $T_i \sim \mathrm{Exponential}(d_i)$, and take as the
sample the $\lvert \mathcal{R} \rvert$ units with the smallest keys. The
smallest key belongs to unit $i$ with probability $d_i / \sum_j d_j$, which is
the first draw probability, and the memorylessness of the exponential leaves
the remaining keys, shifted by the realized minimum, independent exponentials
with their original rates, so the second smallest is again drawn with
probability proportional to degree among the survivors. Induction extends the
argument down the whole draw sequence, so the sample has exactly the
distribution of the successive sampling draws
\citep{rosen1997order, efraimidis2006}.

A given unit of degree $d$ is therefore sampled exactly when at most
$\lvert \mathcal{R} \rvert - 1$ other units hold a smaller key. Condition on
the unit's own key taking the value $t$, which occurs with density
$d\, e^{-d t}$. Each other unit of degree $d'$ falls below $t$ independently
with probability $G_{d'}(t)$, so the number of other units below $t$ is
distributed as $A_{-d}(t)$, the $-1$ removing the unit itself from its own
class. Averaging over the key density gives \eqref{eq:ss-inclusion}.
\end{proof}

The count $A_{-d}(t)$ is a convolution of
$\lvert \mathcal{D} \rvert$ binomials, and everything in \eqref{eq:ss-inclusion} is
available in closed form up to the quadrature.

Evaluating \eqref{eq:ss-inclusion} accurately requires some care, because the
integrand has a sharp feature. As $t$ grows, the count $A_{-d}(t)$ passes through the
number of draws and the probability factor drops from one to zero over a narrow band
whose location moves with the sampling fraction. A uniform grid over $(0, \infty)$
misses the band. The implementation instead brackets the transition using the mean and
variance of the count, integrates the flat tails analytically, the lower tail
contributing $1 - e^{-d\, t_{\mathrm{lo}}}$ in closed form for a bracket starting at
$t_{\mathrm{lo}}$, and applies adaptive Gauss--Kronrod quadrature inside the bracket.
The quadrature returns a per-class error estimate, and in practice these are below
$10^{-10}$.

At each quadrature point the probability factor is computed by exact convolution of
the class binomials, truncated at the number of draws. The major computational expense 
is the binomial convolution, whose cost grows quadratically in the number of draws at every quadrature
point. The method is exact to machine precision.

\subsubsection{Fast Normal + Edgeworth Approximation}

The count $A_{-d}(t)$ is a sum of $N - 1$ independent Bernoulli variables, so by the central limit theorem its distribution approaches normality as the population grows. This
suggests replacing the exact convolution with a normal distribution function with an Edgeworth correction for skewness:
$$
\Prob\big(A_{-d}(t) \le \lvert \mathcal{R} \rvert - 1\big) \;\approx\;
\Phi(\zeta) \;-\; \varphi(\zeta)\, \frac{\gamma_{-d}(t)}{6} \big(\zeta^2 - 1\big),
\qquad
\zeta = \frac{\lvert \mathcal{R} \rvert - \tfrac12 - M_{-d}(t)}{\sqrt{V_{-d}(t)}},
$$
where $\Phi$ and $\varphi$ are the standard normal distribution and density
functions, the $\tfrac12$ is a continuity correction, and
$\gamma_{-d}(t) = M_{3,-d}(t)/V_{-d}(t)^{3/2}$ is the skewness of the count. The
mean, variance and third central moment of the count are analytic and are shared by
every class:
$$
M(t) = \sum_{d'} K_{d'}\, G_{d'}(t), \qquad
V(t) = \sum_{d'} K_{d'}\, G_{d'}(t)\,\{1 - G_{d'}(t)\},
$$
$$
M_3(t) = \sum_{d'} K_{d'}\, G_{d'}(t)\,\{1 - G_{d'}(t)\}\,\{1 - 2\,G_{d'}(t)\},
$$
and the leave-one-out versions subtract the single term belonging to class $d$, for
example $M_{-d}(t) = M(t) - G_d(t)$. The cost per
quadrature point falls from quadratic in the number of draws with the exact formulation to
$O(\lvert \mathcal{D} \rvert)$, which makes the computation cheap enough to sit
inside a bootstrap.

The integral \eqref{eq:ss-inclusion} is evaluated over the same bracket and analytic
tails as the exact method, with the interior handled by a fixed Simpson grid. Two
constants govern the grid, the number of nodes and the half-width of the bracket in
standard deviations of the count. The half-width matters as much as the node count.

Whether the approximation is adequate for RDS is settled by certification against
the exact method. We assembled 128 cases in five families: mild truncated
exponential degree distributions at populations from 150 to 5000 and sampling
fractions from 0.01 to 0.99; a power law with tail index 2; realized heavy tails,
Pareto with $\alpha \in \{0.7, 1.0, 1.5\}$, together with the gapped populations of
Section 3.1; hard corners, including near-census sampling up to $n = N - 1$, degree
spreads of three to four orders of magnitude, a dominant single class, and the small-population high-fraction cell where the approximation is weakest; and forty
randomized geometries, which are included to detect a grid that is accurate only for a particular bracket shape. The metric is the largest per-class relative error against
the exact convolution, with class counts kept integer so that the exact method is
well defined. Table~\ref{tab:kernel-certification} reports the worst and median
error within each family. The
median error is below $10^{-5}$ in every family, and the worst error across all 128
cases is $3.4 \times 10^{-3}$, small against the sampling variability of any weight. The largest errors occur in cases with a small population and a high sampling fraction; however, these errors are so small as to be practically irrelevant in
the context of RDS sampling.

\input{tables/tab_3_2_1_certification}

One limitation that both the exact and Monte Carlo methods share is the requirement
that the degree distribution ($K_d$) is integer valued. This is not a problem for any
real degree distribution. However, if the degree distribution is estimated, as is the 
case with the SS estimation algorithm, the estimated distribution must be rounded to 
integers in order to calculate the inclusion rates. The Normal + Edgeworth approximation
on the other hand is defined for non-negative real counts and is continuous between integer values.

\subsection{The SS Fixed-Point Algorithm}
\label{sec:ss-fixed-point}

With the inclusion probabilities available as a deterministic function of the
counts, what remains of Gile's procedure is the outer iteration. The estimand is
unchanged. We solve the estimating equation as Gile stated it,
$$
K_d \;=\; N\, \frac{n_d / \pi_d(K)}{\sum_{d'}\, n_{d'} / \pi_{d'}(K)},
$$
over the admissible region in which every class holds at least its sampled count,
$K_d \ge n_d$, and the counts total $N$. The region is never empty, since the floors
sum to the number of draws, and it is convex. The algorithm is:
\begin{enumerate}
  \item Initialize $K$ at the inverse degree shape, $K_d \propto n_d / d$, scaled
        to total $N$. This is the VH limit, exact as $n/N \to 0$.
  \item Compute $\pi(K)$ by the kernel of Section 3.2.1 and form the target
        $\tilde K$, the right side of the estimating equation projected onto the
        admissible region.
  \item Let $\Delta^{(j)} = \max_d\, \lvert \tilde K_d - K_d \rvert$ be the
        undamped move at iteration $j$. If $\Delta^{(j)}$ falls below the
        tolerance, stop. The tolerance is stated in persons, and its default of
        $\epsilon=10^{-4}$ is far below statistical error.
  \item Otherwise update the damping factor by comparing the move to the previous
        iteration's,
        $$
        \alpha \leftarrow
        \begin{cases}
          \max(0.7\, \alpha,\; 0.02) & \Delta^{(j)} > \Delta^{(j-1)} \\[2pt]
          \min(1.05\, \alpha,\; 1)   & \Delta^{(j)} \le \Delta^{(j-1)},
        \end{cases}
        $$
        with $\Delta^{(0)} = \infty$, so that the first iteration takes the second
        branch. Set $K \leftarrow (1 - \alpha) K + \alpha \tilde K$ and return to
        step 2.
\end{enumerate}
The projection in step 2 clips any class violating its floor to that floor and
rescales the free classes to preserve the total, repeating until no new class
violates; floors bind only near census. Because the admissible region is convex,
the damped average in step 4 is admissible whenever $K$ and $\tilde K$ are. The
damping starts at $0.5$.

Both difficulties of Section 3.1 are addressed directly. All quantities above are deterministic functions of the data. The procedure thus returns the same weights whenever it is run on the same data, and the noise floor of
Figure~\ref{fig:ss-noise-floor} does not exist for it. The cycling is addressed
by the adaptation rule. A period-two cycle is an overshooting map, stepping back and
forth across its own target, and damping shortens the step exactly when the
observed move fails to contract. The map itself stays smooth in the iterate because
the kernel accepts real-valued counts. Continuity also guarantees that a solution
exists. The inclusion probabilities are continuous and positive in the counts, so
the projected map is a continuous map of the admissible region, a closed, bounded
and convex set, into itself, and Brouwer's fixed-point theorem gives at least one
solution. The residual is observable, convergence is declared
only when the undamped move falls below the tolerance, and a fit that fails to
converge reports the failure rather than returning an oscillation phase as an
answer. In practice the iteration converges within tens of iterations on all populations in our test suite, including the scenarios of
Section~\ref{sec:ss-sims}.

On the four populations of Table~\ref{tab:ss-iteration-trace}, the fixed point
returns mean degrees of $178.29$, $63.53$, $11.43$ and $6.03$ against truths of
$178.26$, $63.53$, $11.49$ and $6.05$. The relative errors are
$1.6 \times 10^{-4}$, $0$, $-5.8 \times 10^{-3}$ and
$-3.2 \times 10^{-3}$; on the bimodal extreme population the sample
contains every member of the high-degree classes, so the floors fix their
counts and the remaining class is recovered exactly. These are the same
samples on which the interrupted oscillation
understated the first two truths by roughly an order of magnitude. The calibration
identity of Section 3.1 is satisfied up to quadrature error; for this procedure the
identity checks the kernel rather than the fit, since it holds at any admissible
$K$ whose probabilities are computed correctly.

The weights the estimator returns are the representation weights
$K_{d_i} / n_{d_i}$, which total $N$ and reproduce the fitted table by
construction. At any solution where no floor binds they equal the reciprocal
inclusions $1/\pi_{d_i}$; where a floor binds, the representation weight remains
coherent with the fitted count.

\subsection{Simulations}
\label{sec:ss-sims}

The simulation study compares the fixed point, Gile's implementation and VH on the
design all three address. Each of one hundred replicates per scenario generates a
fresh population of $N = 2000$ degrees from the scenario's generator and draws one
successive sample at the scenario's sampling fraction, drawn exactly through the
exponential key representation of Section~\ref{sec:ss-inclusion}, with no
recruitment tree. The design the estimators model is therefore the design that generated the data, and any deviation from the truth is estimator error rather
than model misspecification. All arms score the identical samples, and the comparisons are therefore paired. The arms are Gile's routine at the RDS package defaults of
Section~\ref{sec:ss}, the fixed point at its defaults, VH, and an oracle, whose
weights are built from the exact inclusion probabilities of
Section~\ref{sec:ss-inclusion} evaluated on the true population. All arms' weights enter the same Hajek construction, and the comparison is thus of inclusion probabilities alone.

Four of the fourteen scenarios, sparse low, bimodal extreme, the two-point
population and the Poisson control, were defined in Section 3.1 and appear here at
the same sampling fractions, the two-point population at $0.45$ and the others at
$0.40$. The remaining scenarios are as follows. A second control, packed, has
degrees uniform on $\{2, 3, 4\}$, three adjacent and heavily populated classes,
sampled at fraction $0.40$. A third, lognormal med=8, rounds a lognormal with
median eight and log scale standard deviation $0.5$ to the nearest integer,
floored at one, giving a well-behaved unimodal shape on the scale of typical
empirical RDS degree data. The Pareto family draws degrees as
$3\,(1 - U)^{-1/\alpha}$ with $U$ uniform on $(0, 1)$, rounded and capped at
$N - 1$, with tail index $\alpha = 2.5$ (finite variance), $1.5$ (infinite
variance), $1.0$ (the mean diverges) and $0.7$ (infinite mean), each sampled at
fraction $0.40$, and with the $\alpha = 0.7$ population repeated at fractions
$0.10$ and $0.05$. The cap at $N - 1$ reflects that nobody can name more alters
than there are other people, so every realized population has a finite mean degree
whatever the generating law; what a small tail index produces is a mean dominated
by the few largest degrees, unstable from replicate to replicate, and that
instability is precisely what the estimators must reconstruct. A second two-point
cell places 80 percent of the population at degrees one to two and the rest at
degrees 28 to 32, sampled at fraction $0.30$. The last scenario, realistic, gives
60 percent of the population degrees uniform on $\{1, 2, 3\}$ and the rest a
lognormal with median 30 and log scale standard deviation $0.5$, capped at 200,
sampled at fraction $0.45$. This places a low-degree mass beneath a lognormal
tail, the shape of empirical RDS degree data.

\input{tables/tab_3_4_weights}

Table~\ref{tab:ss-weights} reports weight accuracy, the root mean square log ratio
of each arm's weights to the oracle's, computed within each replicate and
summarized by the median over replicates. In all fourteen scenarios the fixed point is the most accurate, Gile's
implementation second, and VH third. In the three controls VH's error is $0.065$ to
$0.150$, the price of ignoring depletion at a 40 percent sampling fraction, while
Gile's implementation holds $0.002$ to $0.006$ and the fixed point $0.001$ or
below. Across the four Pareto scenarios at fraction $0.40$, VH's error grows with the tail, from $0.208$ at
$\alpha = 2.5$ to $1.223$ at $\alpha = 0.7$, while both successive sampling
computations stay at $0.010$ or below. The gapped and mixture scenarios separate
the two computations. There, Gile's implementation reaches $0.072$ to $2.249$,
the limit cycle of Section 3.1 expressed as weight error, while the fixed point
stays between $0.008$ and $0.011$.

Table~\ref{tab:ss-meandeg} extends the comparison to the estimated
population mean degree, reporting the mean and the root mean square of the
absolute relative error. In the well-behaved scenarios Gile's implementation and
the fixed point agree to three decimals and both match the oracle. In the gapped
scenarios the fixed point's error is smaller by orders of magnitude: $0.890$
against $0.000$ on bimodal extreme, $0.917$ against $0.000$ on sparse low,
$0.236$ against $0.006$ and $0.064$ against $0.011$ on the two-point cells, and
$0.074$ against $0.009$ on the realistic mixture. VH's errors on these scenarios
run $0.480$ to $0.959$. Nowhere in either table is the fixed point worse than
Gile's implementation, and the many ties are exact ties, cells where the five iterations end close to the solution both computations share. In the two reduced-fraction Pareto cells the estimated weights report smaller mean error than the
oracle itself, $0.116$ and $0.117$ against $0.190$ at fraction $0.05$. An exactly
weighted estimate is not the minimum error estimate in every cell. On an infinite-mean population sampled thinly the oracle weights inherit the full variability of
the largest degree classes, and a biased estimate of those classes can be closer on average. The cell is intrinsically hard, and the comparison there says
little about either computation.

\input{tables/tab_3_4_meandeg}

The weight errors reach substantive estimates. In a companion run of 40
replicates on the sparse low population, outcomes were constructed from the
degrees themselves, indicators of degree at or below the population's 35th
percentile, at or above its 85th, and a Bernoulli outcome independent of degree,
and each arm's estimate was scored against the truth. Gile's implementation
misses the low-degree share by $+0.30$ in median bias and the rare high-degree
share by $-0.14$, and understates the mean degree by 92 percent, while the fixed
point's biases on all three are below $10^{-3}$, at the oracle's level. The
outcome independent of degree is estimated to within a percent by every arm.

\section{The Reversible Homophily Configuration Graph Estimator}
\label{sec:hcg}

The homophily configuration graph extends the configuration graph of
Section~\ref{sec:ss} by giving edge ends group preferences. A graph on the $N$
vertices is formed in four steps \citep{fellows2019}:
\begin{enumerate}
  \item attach to each vertex $i$ a number of edge ends equal to its degree $d_i$;
  \item assign each edge end of vertex $i$ an alter group, independently, with
        probability $\theta_{y_i, l}$ for group $l$;
  \item for each pair of groups $k$ and $l$, match the edge ends in group $k$
        with alter group $l$ to the edge ends in group $l$ with alter group $k$,
        completely at random, forming reciprocated ties;
  \item let any edge ends left unmatched form directed ties into their alter
        group, attaching with probability proportional to degree.
\end{enumerate}
The mismatch in step 4 arises because the two groups need not hold exactly equal
numbers of edge ends pointing at one another; its expected share of all ties
vanishes as $N$ grows \citep{fellows2019}. Writing $\Fkl = N_k \dbar_k \thetakl$
for the expected number of edge ends in group $k$ whose ties lead to group $l$,
the tie counting relation of Section~\ref{sec:background} becomes the balance
identity $\Fkl = F_{l,k}$. We write $f_k = \sum_l \Fkl$ for the flow's row sums,
the total number of edge ends held by group $k$. Because every edge end of group
$k$ has some alter group, $f_k = N_k \dbar_k$.

Under this model \citet{fellows2019} derived the likelihood of the observed
recruitment sequence conditional on the group mean degrees. Each recruitment is a
draw along a random unused edge of the recruiter, so the probability that the
$i$th subject belongs to its observed group is the probability that the edge
leads to that group and to a not yet sampled member of it, against the same
quantity summed over all groups. The result is
$$
L(\theta \mid s, \dbar) \;\propto\; \prod_{i \in \mathcal{R}}
\theta_{y_{r^i}, y_{s^i}}\,
\frac{u^i_{y_{s^i}} \big/ \big(N_{y_{s^i}} \dbar_{y_{s^i}}\big)}
     {\sum_k \theta_{y_{r^i}, k}\; u^i_k \big/ \big(N_k \dbar_k\big)},
\qquad
u^i_k = N_k \dbar_k - \sum_{i' \in s^{<i} \cap\, g_k} d_{i'},
$$
where $s^i$ denotes the $i$th subject in order of entry, $r^i$ that subject's
recruiter, $s^{<i}$ the set of subjects sampled before the $i$th, seeds
included, and $u^i_k$ the number of edge ends of group $k$ not attached to
sampled subjects at time $i$. The factors run over the recruits while the depletion counts
every earlier subject, so the seeds deplete the pool without contributing
factors. We refer the reader to \citet{fellows2019} for the derivation. The
group sizes enter as $N_k = N \ybar_k$, with the proportions tied to the
transitions through the generalization of Section~\ref{sec:background}'s two-group relation,
$$
\ybar_l \;\propto\; \left( \sum_k
  \frac{\theta_{l,k}\, \dbar_l}{\theta_{k,l}\, \dbar_k} \right)^{-1},
$$
normalized to sum to one.

The 2019 estimator alternates between the degrees and the transitions:
\begin{enumerate}
  \item initialize $\hat y$ at the SH estimates;
  \item estimate each group's mean degree $\hat d_k$ by Gile's SS estimator
        applied to the group's sampled members at population size $N \hat y_k$;
  \item with the mean degrees fixed, maximize $L$ over the transition matrix
        $\theta$, constrained only to have rows summing to one;
  \item update the proportions from the display above at the fitted
        $\hat\theta$ and $\hat d$, normalizing to sum to one;
  \item iterate steps 2 through 4 until the proportions stabilize.
\end{enumerate}

An area for improvement in this procedure is in step 3. The population quantities satisfy the
balance identity, and the maximizer of step 3 need not. A row stochastic
transition matrix has $m(m-1)$ free parameters, while balance ties the
transitions to the proportions and leaves $m(m+1)/2 - 1$. At $m = 2$ the two
counts agree, and every fitted transition matrix is consistent with some
population. At $m \ge 3$ they differ, and the fitted transitions generically
satisfy no balance relation at all. The relation used in step 4 extracts from
the fit one implied size ratio for each pair of groups, and when balance fails
these pairwise ratios are mutually inconsistent, in the sense that the ratio
implied for groups $k$ and $j$ need not agree with the product of the ratios
implied along $k$, $l$, $j$. Step 4 then aggregates the inconsistent ratios
harmonically, its unnormalized proportions do not sum to one, and normalizing them does not resolve the inconsistency. This is the
same inconsistency that data smoothing, discussed in
Section~\ref{sec:background}, addresses by averaging.

Our modification is a reparameterization. Rather than the transition matrix, we
parameterize the likelihood by the flow: a symmetric matrix $F$ with
nonnegative entries, defined up to a positive scale, from which everything else
is derived,
$$
\thetakl = \frac{\Fkl}{f_k}, \qquad
\ybar_l \propto \frac{f_l}{\dbar_l}, \qquad
N_l = N \ybar_l .
$$
No generality is lost. The free parameters of $F$, its upper triangle and
diagonal less one for scale, number $m(m+1)/2 - 1$, which is exactly the count
of a row stochastic $\theta$ constrained by balance together with a vector of
proportions on the simplex. Every transition matrix reachable in this
parameterization satisfies balance by construction, the proportions read off
the row sums, and the normalization of $\ybar$ only removes the arbitrary scale of $F$.

Our estimator alternates as before, with two substitutions, and these are the
only two. The degree step, step 2, replaces Gile's Monte Carlo
iteration with the SS fixed point of Section~\ref{sec:ss-fixed-point}, run
within each group at population size $N \hat y_k$ on the group's sampled
degrees. The transition step, step 3, replaces the unconstrained maximization
with maximization of $L$ in the flow parameterization, carried out over the
logarithms of the free cells of $F$ by a quasi-Newton method, with one cell
held fixed to set the scale. The proportions of step 4 become
$\hat y_l \propto f_l / \hat d_l$, and the outer iteration continues until the
largest change in $\hat y$ falls below a tolerance of $\epsilon$ (set to $10^{-4}$ in practice). Each step is a deterministic map, and the estimator is thus deterministic. As in
Section~\ref{sec:ss-fixed-point} we prove no convergence theorem, and the two
steps do not share a single objective, since the degree step solves an
estimating equation rather than maximizing a likelihood, so no coordinate
ascent argument applies. Convergence is instead verified on every fit. The change in $\hat y$ is observable, and a fit that fails to converge reports the
failure.

The likelihood is defined only where no group is over depleted. Every $u^i_k$
entering a factor must remain positive, which requires each group's edge end
total to exceed the largest depletion the sample imposes on it,
$N_k \dbar_k \ge \mathrm{maxdep}_k$, where $\mathrm{maxdep}_k$ is the total
degree of group $k$'s sampled members, seeds included, at the sample's final
recruitment. In terms of the proportions these are floors,
$$
\hat y_k \;\ge\; \frac{\mathrm{maxdep}_k}{N \dbar_k},
$$
and a feasible flow exists exactly when the floors sum to less than one, a
condition checked in closed form before any optimization begins. When it
fails, near census, the estimator refuses to fit rather than falling back to
an alternative. When it holds, feasibility is maintained in two places. At
entry, the starting flow is projected into the region. The implied proportions
are water filled onto the floors inflated by a margin of
$\min\{1/4, (1 - S)/(2S)\}$ with $S$ the sum of the floors, holding violating
groups at their floors and rescaling the free mass until nothing violates, and
the flow is then rescaled as $F \leftarrow \mathrm{diag}(s)\, F\,
\mathrm{diag}(s)$, a Sinkhorn iteration choosing $s$ to reproduce the target
row sums while preserving both the symmetry and the support pattern of $F$.
Within the optimization, a sloped penalty on infeasible evaluations returns subsequent quasi-Newton iterates to the feasible region when a line search produces an infeasible point.
The projection at entry is necessary, because an optimizer started outside the
region converges to the penalty's basin rather than to the likelihood's
interior.

\subsection{Small-Fraction Limit}
\label{sec:hcg-small}

As the sampling fraction becomes small, every $u^i_k / (N_k \dbar_k)$ tends to
one and the likelihood of Section~\ref{sec:hcg} collapses to
$$
L(\theta \mid s) \;\propto\; \prod_{i \in \mathcal{R}} \theta_{y_{r^i}, y_{s^i}}
\;=\; \prod_{k,l} \theta_{k,l}^{\,\tkl},
\qquad
\tkl = \sum_{i \in \mathcal{R}} I(y_{r^i} = k)\; I(y_{s^i} = l),
$$
the likelihood of a Markov chain over the groups observed through its
recruitment transitions. Its unconstrained maximizer is the raw cross
tabulation $\hat\theta^{\mathrm{raw}}$ of Section~\ref{sec:background}. The
small-fraction branch of our estimator maximizes instead in the flow
parameterization, where the log likelihood depends on the data only through the
pooled counts:
$$
\ell(F) = \sum_{k < l} \big(\tkl + t_{l,k}\big) \log \Fkl
\;+\; \sum_k t_{k,k} \log F_{k,k}
\;-\; \sum_k t_{k,\cdot} \log f_k,
$$
with $t_{k,\cdot} = \sum_l \tkl$ the number of recruitments made by group $k$.
The stationary conditions of $\ell$ rearrange into a self-consistent update,
$$
\Fkl \;\leftarrow\; \frac{\tkl + t_{l,k}}{t_{k,\cdot}/f_k + t_{l,\cdot}/f_l},
\qquad
F_{k,k} \;\leftarrow\; \frac{t_{k,k}\, f_k}{t_{k,\cdot}},
$$
iterated with the row sums refreshed each pass until the largest change in $F$
falls below $10^{-12}$, after which the fitted transitions are read off as
$\hat\theta_{k,l} = \Fkl / f_k$.

The constrained fit has been studied in three separate literatures, and the estimator uses a result from each.

The first concerns the constraint. A chain with stationary distribution $q$ is
reversible when $q_k \thetakl = q_l \theta_{l,k}$ for every pair of groups, which
is the balance identity $\Fkl = F_{l,k}$ of Section~\ref{sec:hcg} written for the
flow. \citet{kolmogorov1936}, translated in \citet{kolmogorov1992}, characterized these chains through their transition probabilities alone, showing that an irreducible chain is reversible exactly when the product
of the transition probabilities around every cycle of groups equals the product
around the same cycle traversed in reverse. Parameterizing by a symmetric flow
therefore reaches every reversible chain and no other, and the balance constraint
of the HCG model is the statement that the recruitment chain is reversible.

The second concerns the likelihood. Suppose the counts $\tkl$ are independent
Poisson variables with means $\E[\tkl] = a_k \Fkl$, where $F$ is symmetric and
the row factors $a_k$ are free. Maximizing over $a_k$ gives
$\hat a_k = t_{k,\cdot} / f_k$, and substituting it back recovers $\ell(F)$ up to
a constant. On the log scale this mean structure is
$\log \E[\tkl] = \alpha_k + \beta_l + \gamma_{k,l}$ with $\gamma$ symmetric, the
quasi-symmetry model of categorical data analysis
\citep{caussinus1965, agresti2013}, and \citet{mccullagh1982} showed that quasi-symmetry of a table of transition counts is equivalent to reversibility of the
chain that generated it. Two consequences follow. The fit is a log-linear model,
so its log likelihood is concave in the log-linear parameters, and the fitted
transitions are unique whenever a maximizer exists. The fit can also be
reproduced with any Poisson regression routine by fitting row, column and
symmetric pair effects and normalizing the fitted rows.

The third concerns the computation. The update above was proposed for
reversible Markov state models of molecular dynamics, in an appendix of
\citet{bowman2009}. \citet{trendelkampschroer2015} state it in a reduced form,
as an iteration on the stationary distribution, compare it with alternative
solvers, and note that the problem becomes convex in the logarithms of the flow,
which again gives uniqueness of the estimate.

The full small-fraction estimator combines the transition fit with the within-group degree machinery of Section~\ref{sec:background}. With $\hat d_l$ the
harmonic mean of the recruit degrees in group $l$, the estimate is
$$
\hat y_l \;\propto\; \frac{f_l}{\hat d_l},
$$
normalized to sum to one. No alternation is needed, because in this limit the
transition likelihood does not involve the proportions. The estimator is a
single pass of the fixed point followed by the display above.

At $m = 2$ the balance constraint costs nothing. The counting of
Section~\ref{sec:hcg} gives $m(m+1)/2 - 1 = 2$ free flow parameters against
$m(m-1) = 2$ for an unconstrained transition matrix, and every two-state
transition matrix is reversible with respect to some pair of proportions, so
the constrained and unconstrained maximizers coincide. The fixed point returns
$\hat\theta^{\mathrm{raw}}$, and the small-fraction estimator agrees exactly
with $\hat y^{\mathrm{SH}}$ in the seed-excluded form of
Section~\ref{sec:background}. SH is the small-fraction HCG maximum likelihood
estimator at $m = 2$. At $m \ge 3$ the two differ where balance binds.

The data-smoothed estimator of Section~\ref{sec:background} reaches the same
constraint set from the other side. Smoothing forms the estimated flow
$\hat F_{k,l} = \hat q_k\, \hat\theta^{\mathrm{raw}}_{k,l}$ and replaces it
with the average $\tfrac12 (\hat F + \hat F^{\top})$, a projection of the raw
fit onto the symmetric flows, while the estimator here maximizes the
likelihood over that set. The two constructions differ at the degenerate configurations. A group that made no recruitments gives an all zero row of the
cross tabulation, its row normalization is $0/0$, and the chain the smoothing
needs is undefined. The RDS package fills every cell of such a row with the
constant $0.1$. The maximum likelihood
route needs no such arbitrary constant. A cell with no recruitments in either
direction is a structural zero of the flow, and a group that was sampled but
never recruited into from another group has no identified prevalence; our fit
refuses such a configuration and names the offending groups. This configuration 
occurs only when one group contains only seeds.

\subsection{Simulations}
\label{sec:hcg-sims}

All simulated recruitment in this paper is produced by a single process,
which we describe once here. A population with known group memberships and
degrees is realized as a network, in this section an empirical graph and in
later sections a graph generated from the HCG construction, and recruitment is
a crawl over the realized edges in continuous time:
\begin{enumerate}
  \item seeds are drawn from the population according to the study's seed
        design and enter the sample at time zero;
  \item every sampled subject who holds an unused coupon and an unsampled
        neighbor waits an exponentially distributed interval, at a rate given
        by the subject's recruitment activity, and on waking recruits one
        individual chosen uniformly at random from among their unsampled
        neighbors, up to the coupon limit;
  \item if no sampled subject is able to recruit, the frontier having died
        out, a fresh seed is drawn and the crawl continues;
  \item sampling stops when the target sample size is reached, and every
        subject's entry time is recorded.
\end{enumerate}
By the memorylessness of the exponential clocks, each recruitment is made by an
eligible recruiter chosen with probability proportional to activity, so
differential recruitment by group is a rate multiplier. Recruitment follows
realized edges. A subject can never recruit more alters than they have, and
every recruitment removes edge ends from the unsampled pool, the depletion
that the likelihood of Section~\ref{sec:hcg} models.

The panel crawls seven empirical networks. Each simulation draws eight seeds
and runs with three coupons to a sample size of $n = 450$ or $n = 900$, under
three recruitment conditions: neutral, in which seeds are drawn uniformly and
every group has equal activity; differential recruitment activity, in which the focal
group recruits at twice the rate of the rest; and seed bias, in which every
seed is drawn from the focal group. The focal group is each network's
smallest, where estimation is hardest, and the tables report the signed bias
of its estimated proportion. Five estimators are fit to every sample: the
sample proportion, VH, the SS fixed point, and the two branches of the HCG
estimator. Each of the 42 cells holds 5{,}000 simulations, 210{,}000 in all,
and no fit in any cell produced a refusal, an unidentified transition
structure or an error. Across networks and sample sizes the sampling fraction
spans $0.05$, on the larger Twitch network at $n = 450$, to $0.91$, on the email network at $n = 900$. The panel thus covers both the small-fraction regime and deep enumeration.

Table~\ref{tab:panel-networks} summarizes the networks. cora
\citep{mccallum2000} is a citation network of computer science papers from the
LINQS collection, its outcome the paper's topic coarsened to the three largest
topics plus a pooled remainder. Its homophily is strong ($+0.80$) and its mean degree is four. Recruitment chains therefore rarely cross between topics, and each subject provides little information about the mixing. email \citep{yin2017},
from the SNAP repository \citep{snap}, records messages within a European
research institution, the outcome the sender's department, again the top three
plus a remainder, at homophily $+0.47$. Its challenge is its size. At
$N = 986$, a sample of $900$ enumerates 91 percent of the population, and
every with-replacement approximation has failed long before the sample
completes. hamster \citep{kunegis2013}, the Petster
friendship network from KONECT, has species as its outcome at homophily
$+0.19$, the panel's near-neutral case. lastfm
\citep{rozemberczki2020, snap} is a social network of LastFM users in Asian
countries, the outcome the user's country, and it is the panel's extreme
case, with homophily $+0.88$ across four groups at small sampling fractions,
so that chains started in one country tend to stay there and between-group recruitments are rare. polblogs \citep{adamicglance2005}, from the
Netzschleuder repository \citep{netzschleuder}, links United States political
blogs of the 2004 election season into two near-equal groups at homophily
$+0.81$, and at $n = 900$ its sampling fraction is $0.74$, combining strong homophily with deep enumeration. The two Twitch networks, German and Portuguese
language streamer friendships \citep{rozemberczki2021, snap}, have partner status as the outcome and mix heterophilously, partners preferentially tying
to non partners ($-0.25$ and $-0.27$). Their outcome is also strongly degree
linked, partners holding five to eight times the mean degree of non partners.
A rare group that is also the high-degree group is the adversarial case for
degree weighting, and the sample proportion misses it by $0.13$ to $0.25$
even under neutral recruitment.

\input{tables/tab_4_2_networks}

Table~\ref{tab:panel-ranks} ranks the five estimators within each cell by
absolute focal group bias, and Tables~\ref{tab:panel-cells-n450}
and~\ref{tab:panel-cells-n900} give every cell. The HCG small-fraction
estimator has the best mean rank, $2.05$, and is the most accurate estimator
in 24 of the 42 cells; the finite-population branch follows at $2.41$. The SS fixed point ranks in the middle at $3.31$ and is the worst estimator in no
cell. The sample proportion and VH divide the bottom, worst in 19 and 17
cells.

\input{tables/tab_4_2_ranks}

The differences among the estimators depend mainly on the recruitment condition. Under neutral recruitment the weighted
estimators are close to unbiased on almost every network, while the sample
proportion fails where the outcome is tied to degree, by $0.13$ to $0.25$ on
the Twitch networks and by $0.05$ on lastfm. Degree weighting removes most of the sample proportion's bias on the Twitch networks, with VH between $0.000$ and $-0.05$ across those cells.
Under differential recruitment activity and seed bias the design-based estimators are strongly biased on the high-homophily networks. At $n = 450$ VH reaches
$+0.31$ on cora under seed bias, $+0.35$ and $+0.58$ on lastfm under the two
conditions, and $+0.32$ on polblogs under differential activity, with the SS
fixed point within $0.03$ of VH throughout, since at these fractions
depletion is not the main source of bias. The HCG small-fraction estimator
has smaller biases in the same cells, $+0.08$ on cora, $+0.13$ on lastfm and $+0.02$ on polblogs. This is the robustness to differential
recruitment activity and seed bias that motivated the estimator \citep{fellows2019}.

The two HCG branches differ in the deep enumeration cells. On polblogs
at $n = 900$, a sampling fraction of $0.74$, the small-fraction branch
has its largest biases in the panel, $-0.14$ under differential recruitment activity and
$-0.11$ under seed bias, while the finite-population branch's biases are $+0.07$ and $+0.05$. On email at $n = 900$, fraction $0.91$, the same pattern appears
at smaller scale, $-0.02$ against $-0.001$ under seed bias. The small-fraction branch ignores the depletion that dominates these cells.
At fractions below roughly one half the two branches are otherwise close,
and the small-fraction branch is often the nearer of the two, which is why we
report both throughout. Deep enumeration also inverts the usual ordering. On
polblogs at $n = 900$ the sample proportion is nearly unbiased under every
condition, a sample of three quarters of the population resembling the
population, while VH overcorrects, reaching $+0.21$ under differential
activity.

\input{tables/tab_4_2_cells_n450}
\input{tables/tab_4_2_cells_n900}

\section{Moving Beyond Convenience Seeds}
\label{sec:seeds}

The treatment of seeds in RDS has been somewhat contradictory. On the one hand,
we recognize, on a theoretical basis, that seeds are posited to tell us nothing about the
population under study. They are merely a foot, wedged into the door
giving us access to the population but not insight. As such, their contribution to  RDS
estimates should be minimized.

On the other hand, practical studies rarely if ever exclude seeds or put zero weight on them. 
While HCG and SH only utilize the connections between seeds and their
subsequent recruits to draw inferences, VH and SS use these values directly
as if they were valid statistical samples. If there are recommendations to throw out
seed data, or for that matter the first waves of recruitment on the grounds that 
equilibrium has not been obtained, they are not heeded in practice.

We believe that there is opportunity in moving beyond the simple binary that
seeds are either non-random or just another observation of the RDS. Given the
experience that we have with populations under study there is now the opportunity 
to choose seed samples more rigorously, in ways that reduce bias and estimate
variance.

In particular, when doing repeated surveys of a population over time, seeds could
be selected from among those sampled in the previous RDS (see for example 
\citet{rudolph2024}). Selected randomly, those seeds would not be convenience; rather, they would be 
selected approximately with probability proportional to degree (PPD). 

One can imagine a whole host of ways to obtain initial samples. \citet{raymond2019starfish}
proposed starfish sampling, in which many seeds are selected via another hard-to-reach
population sampling method (time-location sampling in their case) and then just
a few waves of RDS are performed. In starfish sampling seeds represent a large proportion
of the total sample. Throwing the seed information away in this case would be wasteful.

Seeds might also be selected from a general population survey as in \citet{middleton2022} and \citet{gfems2022apparel}.
General population surveys may not be able to select a large sample from an at-risk population
due to its small size, but may be useful as random seed generators.

The correct way to handle such designs is by letting the analyst declare them and provide
seed survey weights. Under a declared design
each seed $i$ carries a design weight $w_i$ proportional to the reciprocal
of its selection probability, and only relative weights matter. Weights are scaled
so that they sum to the effective sample size of the seeds. One way to scale to effective sample size is to utilize
Kish's formula \citep{kish1965},
$$
n_{\mathrm{eff}} \;=\;
\frac{\big(\sum_{i \in \mathcal{S}} w_i\big)^2}
     {\sum_{i \in \mathcal{S}} w_i^2},
$$
a ratio that is itself unchanged by the scaling, so the convention is well
defined. This follows the usual practice for weighted likelihoods
\citep{pfeffermann1998, rabehesketh2006}. Equal weights leave the total at
the number of seeds. Unequal weights reduce it to the number of seeds divided by
Kish's design effect, $1 + \mathrm{cv}^2(w)$, so that the seeds of an unequal
probability design together count for fewer seeds than were drawn.

The two estimators incorporate a declared design in different ways.
Section~\ref{sec:seed-ss} shows that the SS estimator requires no change to
its fixed point; seed selection is a second frame, and the design enters
entirely through the inclusion probabilities. The HCG estimator is a
likelihood over the recruitment sequence, and there the design must enter
the likelihood itself, which Section~\ref{sec:seed-hcg} develops and then
measures by simulation.

\subsection{Incorporating Seed Weights into the SS Estimator}
\label{sec:seed-ss}

Under a declared seed design, every subject can enter the sample in two ways. A
subject may be selected as a seed, or, failing that, recruited through the
RDS link tracing. Treating the two selection mechanisms as frames, a subject's inclusion probability
combines a seed channel $\pi^S_i$ with a recruitment channel evaluated on the population with the seeds removed:
$$
\pi_i \;=\; \pi^S_i + \big(1 - \pi^S_i\big)\, \pi^{R\prime}_i .
$$
The construction assumes the seed frame covers the whole population, so that
every member has a positive probability of inclusion through at least one of the two mechanisms.

$\pi^S_i$ is defined separately for seeds and recruits. For seeds we rescale the weights to 
expansion form, $\tilde w_i = w_i N \big/
\sum_{j \in \mathcal{S}} w_j$, and set $\pi^S_i = 1 / \tilde w_i$. These are
the same design weights as in the opening of this section under a second
normalization, since here they act as selection probabilities from a frame
of $N$ rather than as information content in a likelihood; conflating the two normalizations rescales the seed information by the design
effect. For non-seeds, we do not observe the probability that they would
have been selected as a seed if they had not been selected as a recruit.
If the seeds were sampled by SRS, then we can calculate the inclusion probability
exactly as $\pi^S_i = n_S / N$. If the seeds were selected with probability proportional
to degree (PPD), then $\pi^S_i = n_S\, d_i / (N
\dbar)$, with $\dbar$ the mean degree at the current fit. A study whose true
seed selection probabilities are neither uniform nor proportional to degree may not 
have an exact $\pi^S_i$ formula, in which case the SRS formula may be used on the
basis that it is on average correct. 

The recruitment channel $\pi^{R\prime}_i$ is the inclusion
probability of Section~\ref{sec:ss-inclusion} computed on the seed-depleted
table $K' = K - S$, where $S_d$ counts the seeds at degree $d$, at
$\lvert \mathcal{R} \rvert$ draws. A seed's own recruitment channel is
evaluated with its unit restored to the pool, since conditional on not
having entered as a seed it would have been available to recruitment. As
$n/N \to 0$ the recruitment channel becomes proportional to degree, the VH
limit of Section~\ref{sec:ss}.

The channels and the degree table determine one another, so the fit is a
joint fixed point. Each subject carries the weight $1/\pi_i(K)$, the class sums of those weights give an updated table, and this update is projected
onto the same floors as Section~\ref{sec:ss-fixed-point}:
$$
K_d \;\propto\; \sum_{i :\, d_i = d} \frac{1}{\pi_i(K)},
\qquad
K_d \ge n_d, \qquad \sum_d K_d = N,
$$
with the depletion $K' = K - S$ recomputed inside every pass. The damped
iteration, its tolerance and its diagnostics are those of
Section~\ref{sec:ss-fixed-point}, unchanged. The estimator is the Hajek
estimator in the weights $1/\pi_i$, and its sums now run over every subject.
Under a declared design the seeds enter the sums from which
Section~\ref{sec:background} excluded them.

The convenience default is the boundary of the same formula. A convenience
seed, conditioned on being the seed it is, was selected with certainty, so
its seed channel is $\pi^S_i = 1$ and its combined inclusion is exactly
$\pi_i = 1$. A convenience recruit has no seed channel, $\pi^S_i = 0$,
leaving only the depleted recruitment channel. The boundary is a statement
about inclusion probabilities. A conditioned seed's weight is $1/\pi_i = 1$,
a certainty unit that represents only itself, and this weight of one is
unrelated to the effective sample size scaled design weights of the section
opening, which exist only under a declared design. At the boundary the system reduces to the seed-excluded estimator of Section~\ref{sec:ss}.

\input{tables/tab_5_1_seed_weights}

Table~\ref{tab:seed-weights-fitted} reports the accuracy of the construction as computed by the fitted estimator. The populations are two-group HCG populations generated from the
construction of Section~\ref{sec:hcg}, with group shares 60 and 40 percent
and flow interpolating between within-group and proportional mixing,
$F = \lambda\, f f^{\top} / f_\cdot + (1 - \lambda)\, \mathrm{diag}(f)$ at
$\lambda = 0.45$, where $f_\cdot = \sum_k f_k$. Degrees are either light,
uniform on four to ten in one group and three to eight in the other, or
heavy, a capped Poisson lognormal mixture with means matched to the light
arm and a tail reaching degree 40. Samples of $n = 400$ are drawn by the
recruitment process of Section~\ref{sec:hcg-sims} with 20, 40 or 100 seeds
at sampling fractions from 0.02 to 0.8, and each cell holds 400 fits,
averaged over the SRS and PPD designs. The fitted channels are taken from a
seeded HCG fit, so the table reports the channels the fitted estimator
actually produces. The true inclusion probabilities are calculated via the Monte Carlo
inclusion frequency in the in 2{,}500 samples drawn from the design. 
The RMS log ratios run $0.022$ to $0.064$, larger under heavy
tails and generally declining in the sampling fraction, and the mean degree
errors reach at most $0.039$. Evaluated at the true population parameters
rather than the fitted ones, the same construction has a bias of at most
$2.4 \times 10^{-4}$ across all 60 cells. The combination itself is
essentially exact, and the remaining error is due to estimating the table and the channels from a single sample.

\subsection{Incorporating Seed Weights into the HCG Estimator}
\label{sec:seed-hcg}

The likelihood of Section~\ref{sec:hcg} conditions on the seeds. Their
groups and degrees enter every factor as constants, they deplete the pool,
and no factor depends on how they were selected. A design-based estimator can incorporate a seed design as a reweighting, as in Section~\ref{sec:seed-ss}. A likelihood cannot. The design
is information about how the seeds were produced, and using it means
conditioning on less. The seeds are then treated as data, drawn from the population with
known relative probabilities, and the likelihood includes a factor for them.

Under a declared design with weights $w_i$, scaled to the effective sample
size as in the opening of this section, the seeds contribute a weighted
multinomial factor in the proportions:
$$
\ell_{\mathrm{seed}} \;=\; \sum_{i \in \mathcal{S}} w_i \log \ybar_{y_i}
\;=\; \sum_k W_k \log \ybar_k,
\qquad
W_k = \sum_{i \in \mathcal{S} \cap g_k} w_i,
$$
where $W_k$ is the weighted seed tally of group $k$. This is where the effective sample size convention is used. The factor treats the seeds as
$n_{\mathrm{eff}}$ draws' worth of information about the proportions, no
more. The full log likelihood adds $\ell_{\mathrm{seed}}$ to the log of the
recruitment likelihood of Section~\ref{sec:hcg}, whose factors are
unchanged.

In the flow parameterization $\ybar_k \propto f_k / \dbar_k$, so the seed
factor couples directly to the flow:
$$
\ell_{\mathrm{seed}}(F) \;=\; \sum_k W_k \log \frac{f_k}{\dbar_k}
\;-\; W_\cdot \log\!\left( \sum_j \frac{f_j}{\dbar_j} \right),
\qquad
W_\cdot = \sum_k W_k .
$$
In the small-fraction branch the stationary conditions of the augmented
objective rearrange, as in Section~\ref{sec:hcg-small}, into a fixed point:
$$
\Fkl \;\leftarrow\;
\frac{\tkl + t_{l,k}}
     {\dfrac{t_{k,\cdot} - W_k}{f_k} + \dfrac{t_{l,\cdot} - W_l}{f_l}
      + \nu\left( \dfrac{1}{\dbar_k} + \dfrac{1}{\dbar_l} \right)},
\qquad
\nu = \frac{W_\cdot}{\sum_j f_j / \dbar_j},
$$
with $\nu$ refreshed at every sweep. At $W \equiv 0$ this is the update of
Section~\ref{sec:hcg-small} exactly. The augmented objective need not be concave, and the
implementation therefore accepts each sweep through a monotone backtracking
line search, declaring convergence when the objective stops improving.

The finite-population branch changes in the same way and no other. The seed factor is added to the flow-parameterized objective of Section~\ref{sec:hcg}, and
the same quasi-Newton algorithm maximizes the sum. On the degree side, each
group's mean degree comes from the seeded solver of
Section~\ref{sec:seed-ss} applied within the group, with the seed channel's
rate and scale taken from the whole population.
These same per group solves compute each subject's combined inclusion
$\pi_i$ of Section~\ref{sec:seed-ss} within its group, and the fitted
subject weights are $1/\pi_i$, scaled to total $N$. The weights of the grouped estimator are thus given by the dual frame construction, and it is these
fitted channels that Table~\ref{tab:seed-weights-fitted} measured. The
alternation, its convergence check and its diagnostics are those of
Section~\ref{sec:hcg}. With the fitted transitions and degrees in hand, the
proportions are $\hat y_k \propto f_k / \hat d_k$ as before, and they now depend on the seeds through both the factor and the depletion.

For an in model validation of HCG with random seeds, we generated 
a synthetic population containing $N = 10{,}000$ members with
two groups of 6{,}000 and 4{,}000, so the focal proportion is $0.6$, with
flow at $\lambda = 0.45$. Degrees are light, uniform on four to ten and
three to eight by group, or heavy, a discretized Pareto with tail index 2
capped at degree 400. Each of 5{,}000 simulations per cell generates an RDS
sample of $n = 360$ by the process of Section~\ref{sec:hcg-sims}, with 20
to 90 seeds drawn by PPD, the case in which the design weights actually
vary. Two estimators are fit to every sample, one supplied with the seed
weights and the PPD declaration and one ignoring the design. Both are
essentially unbiased throughout, and no bias in Table~\ref{tab:seed-bias}
exceeds $0.003$ in absolute value.

Table~\ref{tab:seed-bias} reports the standard deviation of each
estimator across the simulations. Declaring the design reduces the standard deviation of the estimator in every cell. At 20 seeds the declared standard deviation is 6
to 8 percent smaller than the convenience one; at 90 seeds, where the
seeds are a quarter of the sample, 26 to 30 percent smaller. More seed
information yields a tighter estimator.

\input{tables/tab_5_3_seed_bias}

\section{Discussion}
\label{sec:discussion}

For many hard-to-reach populations RDS is the only probability-based sampling design that can
be fielded at all. The estimates it produces inform surveillance
and the allocation of services for some of the most vulnerable
groups. The SS and HCG estimators are two modern and popular methods
for generating these estimates. This paper demonstrates improvements in both methods.

The successive sampling estimator gained a deterministic quadrature
and a damped fixed point in place of its Monte Carlo computation,
removing its numerical fragility without changing its target. The HCG
estimator gained a reversible flow parameterization, reducing the
number of free parameters to be estimated, allowing
for more stable estimation. For the first time, seeds selected via
a statistical sampling method can now provide usable information in both estimators,
with a measured improvement in precision.

The empirical panel of Section~\ref{sec:hcg-sims} is the evidence
that the estimator improvements have a demonstrable effect in real networks.
Across 42 cells spanning homophily from $-0.27$ to $+0.88$ and
sampling fractions from $0.05$ to $0.91$, the finite-population HCG
estimator's largest absolute bias is $0.19$, on the most homophilous
network under deliberately biased seeds, and its typical cell is near
zero. The corresponding worst cases are $0.58$ for VH, $0.59$ for the
SS fixed point and $0.62$ for the sample proportion. 

The assumptions these methods do not model remain. Degrees enter
every estimator as reported, and reported degrees carry substantial
measurement error \citep{fellows2022, mclaughlin2024}. Recruitment is modeled as
random among a recruiter's contacts, while real recruiters choose
\citep{tomasgile2011}. The finite-population branches take the
population size as known, and in a genuinely hard-to-reach population $N$ is
itself an estimand \citep{handcock2014popsize, handcock2015biometrics}.

Theoretical advances are of little import if they are not accompanied by
the tools to apply them in the field. For this reason we have developed the
RDS2 package available at [insert url later]. This package provides a straightforward
interface for the methods developed in this paper and is designed with
field researchers in mind.

\section*{Acknowledgments}

\section*{Data Availability Statement}
The seven empirical networks of Section~\ref{sec:hcg-sims} are publicly
available and were obtained on July 23, 2026: cora from the LINQS
collection (\url{https://linqs.org/datasets/}); email, lastfm and the two
Twitch networks from SNAP
(\url{https://snap.stanford.edu/data/email-Eu-core.html},
\url{https://snap.stanford.edu/data/feather-lastfm-social.html},
\url{https://snap.stanford.edu/data/twitch-social-networks.html}); hamster
from KONECT (\url{http://konect.cc/networks/petster-hamster/}); and
polblogs from Netzschleuder (\url{https://networks.skewed.de/net/polblogs}).
All simulated data can be regenerated with the RDS2 package and the
simulation scripts available at [insert url later].

\section*{Use of Artificial Intelligence Tools}
AI was utilized in the editing of the manuscript, writing of simulation code and
for mathematical exploration. All AI generated text and code have been reviewed
and validated by the author.

\bibliographystyle{plainnat}
\bibliography{paper1_estimation}

\end{document}

%% file: tables/tab_3_1_iteration_trace.tex
\begin{table}[ht]
\centering
\caption{The Gile--MC estimate of the population mean degree as a function of the iteration count, on one sample with the Monte Carlo stream held fixed, so that what varies between rows is the iteration alone. Row 5 is the iteration count the routine uses by default. The truth is the population mean degree.}
\label{tab:ss-iteration-trace}
\footnotesize
\begin{tabular}{l rrrr}
\toprule
iteration & sparse\_low f=.40 & bimodal\_ext f=.40 & 2pt q=.65 f=.45 & poisson f=.40 (control) \\
\midrule
1 & $15.083$ & $7.3523$ & $7.7591$ & $6.0274$ \\
2 & $288.72$ & $115.78$ & $15.226$ & $6.0284$ \\
3 & $14.808$ & $7.2602$ & $8.324$ & $6.0277$ \\
4 & $288.73$ & $115.8$ & $14.748$ & $6.0241$ \\
\textbf{5} & $14.903$ & $7.4509$ & $8.5948$ & $6.0268$ \\
6 & $288.71$ & $115.76$ & $14.537$ & $6.0311$ \\
7 & $14.421$ & $7.6097$ & $8.685$ & $6.0294$ \\
8 & $288.72$ & $115.7$ & $14.437$ & $6.0265$ \\
\midrule
truth & $178.26$ & $63.528$ & $11.493$ & $6.048$ \\
\bottomrule
\end{tabular}
\end{table}

%% file: tables/tab_3_2_1_certification.tex
\begin{table}[t]
\centering
\caption{The normal--Edgeworth kernel against the exact successive-sampling inclusion probabilities: the relative error per degree class over 128 cases with integer class counts, summarized within each of the five case families. The two configurations are the quadrature node count and the bracket half-width in standard deviations.}
\label{tab:kernel-certification}
\small
\begin{tabular}{l r rr rr}
\toprule
& & \multicolumn{2}{c}{$(128, 7)$} & \multicolumn{2}{c}{$(200, 7)$} \\ \cmidrule(lr){3-4}\cmidrule(lr){5-6}
family & cases & worst & median & worst & median \\
\midrule
mild truncated exponential & 35 & $3.42{\times}10^{-3}$ & $7.42{\times}10^{-6}$ & $4.95{\times}10^{-4}$ & $5.67{\times}10^{-6}$ \\
power law & 7 & $1.5{\times}10^{-5}$ & $2.59{\times}10^{-7}$ & $1.5{\times}10^{-5}$ & $2.59{\times}10^{-7}$ \\
heavy tailed & 36 & $6.05{\times}10^{-4}$ & $1.04{\times}10^{-6}$ & $3.52{\times}10^{-5}$ & $1.04{\times}10^{-6}$ \\
hard corners & 10 & $2.37{\times}10^{-3}$ & $1.99{\times}10^{-6}$ & $6.45{\times}10^{-4}$ & $1.57{\times}10^{-6}$ \\
randomized geometries & 40 & $1.19{\times}10^{-3}$ & $1.61{\times}10^{-7}$ & $1.28{\times}10^{-4}$ & $1.61{\times}10^{-7}$ \\
\bottomrule
\end{tabular}
\end{table}

%% file: tables/tab_3_4_weights.tex
\begin{table}[t]
\centering
\caption{Weight accuracy on the successive-sampling scenarios: the RMS log ratio of the estimated weights to the exact oracle weights, median over 100 paired replicates. Every arm applies the same Hajek construction, so the comparison is of the inclusion probabilities alone.}
\label{tab:ss-weights}
\footnotesize
\begin{tabular}{l rrr}
\toprule
scenario & VH & Gile--MC & fixed point \\
\midrule
bimodal ext & $2.617$ & $2.037$ & $0.000$ \\
sparse low & $2.979$ & $2.249$ & $0.008$ \\
2pt q=.65 f=.45 & $0.845$ & $0.284$ & $0.010$ \\
2pt q=.80 f=.30 & $0.747$ & $0.072$ & $0.008$ \\
realistic q=.60 & $0.756$ & $0.079$ & $0.011$ \\
packed (control) & $0.065$ & $0.002$ & $0.000$ \\
poisson (control) & $0.093$ & $0.004$ & $0.001$ \\
lognormal med=8 & $0.150$ & $0.006$ & $0.001$ \\
pareto a=2.5 & $0.208$ & $0.004$ & $0.001$ \\
pareto a=1.5 & $0.465$ & $0.006$ & $0.002$ \\
pareto a=1.0 & $0.817$ & $0.007$ & $0.004$ \\
pareto a=0.7 & $1.223$ & $0.010$ & $0.008$ \\
pareto a=0.7 f=.10 & $0.815$ & $0.041$ & $0.030$ \\
pareto a=0.7 f=.05 & $0.504$ & $0.071$ & $0.067$ \\
\bottomrule
\end{tabular}
\end{table}

%% file: tables/tab_3_4_meandeg.tex
\begin{table}[t]
\centering
\caption{Mean-degree recovery on the same replicates: the absolute relative error of the estimated population mean degree, reported as the mean and the RMSE over 100 replicates for each of the four arms. The oracle arm uses the exact inclusion probabilities of the true population.}
\label{tab:ss-meandeg}
\footnotesize
\begin{tabular}{l rrrr rrrr}
\toprule
& \multicolumn{4}{c}{mean} & \multicolumn{4}{c}{RMSE} \\ \cmidrule(lr){2-5}\cmidrule(lr){6-9}
scenario & VH & Gile--MC & FP & oracle & VH & Gile--MC & FP & oracle \\
\midrule
bimodal ext & $0.935$ & $0.890$ & $0.000$ & $0.000$ & $0.935$ & $0.890$ & $0.000$ & $0.000$ \\
sparse low & $0.959$ & $0.917$ & $0.000$ & $0.009$ & $0.959$ & $0.917$ & $0.000$ & $0.011$ \\
2pt q=.65 f=.45 & $0.536$ & $0.236$ & $0.006$ & $0.017$ & $0.536$ & $0.237$ & $0.009$ & $0.023$ \\
2pt q=.80 f=.30 & $0.480$ & $0.064$ & $0.011$ & $0.021$ & $0.480$ & $0.066$ & $0.014$ & $0.027$ \\
realistic q=.60 & $0.491$ & $0.074$ & $0.009$ & $0.021$ & $0.491$ & $0.078$ & $0.011$ & $0.026$ \\
pareto a=0.7 f=.10 & $0.514$ & $0.035$ & $0.033$ & $0.083$ & $0.517$ & $0.045$ & $0.043$ & $0.108$ \\
packed (control) & $0.017$ & $0.006$ & $0.006$ & $0.006$ & $0.019$ & $0.007$ & $0.007$ & $0.007$ \\
poisson (control) & $0.032$ & $0.009$ & $0.009$ & $0.010$ & $0.034$ & $0.012$ & $0.012$ & $0.012$ \\
lognormal med=8 & $0.063$ & $0.012$ & $0.012$ & $0.012$ & $0.065$ & $0.014$ & $0.014$ & $0.015$ \\
pareto a=2.5 & $0.078$ & $0.008$ & $0.008$ & $0.008$ & $0.079$ & $0.010$ & $0.010$ & $0.011$ \\
pareto a=1.5 & $0.291$ & $0.008$ & $0.008$ & $0.011$ & $0.295$ & $0.010$ & $0.010$ & $0.013$ \\
pareto a=1.0 & $0.601$ & $0.006$ & $0.005$ & $0.013$ & $0.603$ & $0.007$ & $0.007$ & $0.017$ \\
pareto a=0.7 & $0.782$ & $0.003$ & $0.003$ & $0.016$ & $0.782$ & $0.004$ & $0.004$ & $0.020$ \\
pareto a=0.7 f=.05 & $0.312$ & $0.117$ & $0.116$ & $0.190$ & $0.337$ & $0.155$ & $0.155$ & $0.250$ \\
\bottomrule
\end{tabular}
\end{table}

%% file: tables/tab_4_2_networks.tex
\begin{table}[t]
\centering
\caption{The seven networks of the empirical panel: the number of nodes $N$ of the study giant component, the Coleman homophily index of the outcome grouping, and the ratio of the largest group mean degree to the smallest. Each network is restricted to nodes with a known outcome before the giant component is taken.}
\label{tab:panel-networks}
\small
\begin{tabular}{l rrr}
\toprule
network & $N$ & Coleman homophily & group degree ratio \\
\midrule
cora & 2485 & $+0.797$ & $1.20$ \\
email & 986 & $+0.469$ & $1.27$ \\
hamster & 1996 & $+0.195$ & $1.36$ \\
lastfm & 7624 & $+0.876$ & $1.37$ \\
polblogs & 1222 & $+0.811$ & $1.02$ \\
twitch\_DE & 9498 & $-0.252$ & $8.25$ \\
twitch\_PTBR & 1912 & $-0.273$ & $5.18$ \\
\bottomrule
\end{tabular}
\end{table}

%% file: tables/tab_4_2_ranks.tex
\begin{table}[t]
\centering
\caption{Ranking of the five estimators within each of the 42 cells of the panel (7 networks $\times$ 3 recruitment conditions $\times$ 2 sample sizes), by absolute focal-group bias. Rank 1 is the smallest absolute bias in that cell. The right-hand columns count the cells at each rank.}
\label{tab:panel-ranks}
\small
\begin{tabular}{l r rrrrr}
\toprule
& & \multicolumn{5}{c}{cells at each rank} \\ \cmidrule(lr){3-7}
estimator & mean rank & 1 & 2 & 3 & 4 & 5 \\
\midrule
crude & $3.738$ & 5 & 1 & 13 & 4 & 19 \\
VH & $3.500$ & 6 & 6 & 8 & 5 & 17 \\
SS fp & $3.310$ & 1 & 9 & 8 & 24 & 0 \\
HCG small & $2.048$ & 24 & 4 & 6 & 4 & 4 \\
HCG finite & $2.405$ & 6 & 22 & 7 & 5 & 2 \\
\bottomrule
\end{tabular}
\end{table}

%% file: tables/tab_4_2_cells_n450.tex
\begin{table}[p]
\centering
\caption{Focal-group bias on the empirical panel at $n = 450$, over 5,000 simulations per cell. The focal group is the smallest group of each network. The three recruitment conditions are neutral, differential activity, in which the focal group recruits at twice the rate, and seed bias, in which every seed is drawn from the focal group. No cell produced a refusal, an unidentified fit or an error.}
\label{tab:panel-cells-n450}
\scriptsize\setlength{\tabcolsep}{3pt}
\begin{tabular}{lll r rrrrr}
\toprule
network & condition & focal group & truth & crude & VH & SS fp & HCG small & HCG finite \\
\midrule
cora & diff\_act & Probabilistic\_Methods & $0.152$ & $0.116$ & $0.140$ & $0.137$ & $0.020$ & $0.032$ \\
 & neutral & Probabilistic\_Methods & $0.152$ & $-0.015$ & $-0.013$ & $-0.013$ & $-0.006$ & $-0.011$ \\
 & seed\_bias & Probabilistic\_Methods & $0.152$ & $0.283$ & $0.313$ & $0.311$ & $0.081$ & $0.135$ \\
email & diff\_act & d1 & $0.063$ & $0.011$ & $0.025$ & $0.020$ & $-0.003$ & $0.000$ \\
 & neutral & d1 & $0.063$ & $-0.004$ & $0.001$ & $-0.001$ & $0.005$ & $-0.002$ \\
 & seed\_bias & d1 & $0.063$ & $0.019$ & $0.031$ & $0.030$ & $-0.019$ & $0.005$ \\
hamster & diff\_act & Dwarf & $0.222$ & $0.033$ & $0.040$ & $0.039$ & $0.004$ & $0.008$ \\
 & neutral & Dwarf & $0.222$ & $-0.004$ & $-0.003$ & $-0.004$ & $-0.002$ & $-0.004$ \\
 & seed\_bias & Dwarf & $0.222$ & $0.039$ & $0.030$ & $0.033$ & $0.008$ & $0.016$ \\
lastfm & diff\_act & c0 & $0.144$ & $0.374$ & $0.353$ & $0.353$ & $0.034$ & $0.075$ \\
 & neutral & c0 & $0.144$ & $0.049$ & $0.019$ & $0.020$ & $0.028$ & $0.031$ \\
 & seed\_bias & c0 & $0.144$ & $0.625$ & $0.584$ & $0.586$ & $0.127$ & $0.187$ \\
polblogs & diff\_act & left & $0.480$ & $0.211$ & $0.315$ & $0.288$ & $0.023$ & $0.117$ \\
 & neutral & left & $0.480$ & $-0.003$ & $0.026$ & $0.020$ & $0.021$ & $0.024$ \\
 & seed\_bias & left & $0.480$ & $0.177$ & $0.272$ & $0.249$ & $0.018$ & $0.126$ \\
twitch\_DE & diff\_act & partner & $0.063$ & $0.239$ & $-0.002$ & $0.004$ & $0.004$ & $0.007$ \\
 & neutral & partner & $0.063$ & $0.246$ & $0.000$ & $0.006$ & $0.001$ & $0.004$ \\
 & seed\_bias & partner & $0.063$ & $0.256$ & $0.000$ & $0.007$ & $0.003$ & $0.006$ \\
twitch\_PTBR & diff\_act & partner & $0.146$ & $0.215$ & $-0.019$ & $0.016$ & $-0.004$ & $0.018$ \\
 & neutral & partner & $0.146$ & $0.221$ & $-0.016$ & $0.020$ & $-0.012$ & $0.012$ \\
 & seed\_bias & partner & $0.146$ & $0.227$ & $-0.016$ & $0.022$ & $-0.009$ & $0.015$ \\
\bottomrule
\end{tabular}
\end{table}

%% file: tables/tab_4_2_cells_n900.tex
\begin{table}[p]
\centering
\caption{Focal-group bias on the empirical panel at $n = 900$, over 5,000 simulations per cell. The focal group is the smallest group of each network. The three recruitment conditions are neutral, differential activity, in which the focal group recruits at twice the rate, and seed bias, in which every seed is drawn from the focal group. No cell produced a refusal, an unidentified fit or an error.}
\label{tab:panel-cells-n900}
\scriptsize\setlength{\tabcolsep}{3pt}
\begin{tabular}{lll r rrrrr}
\toprule
network & condition & focal group & truth & crude & VH & SS fp & HCG small & HCG finite \\
\midrule
cora & diff\_act & Probabilistic\_Methods & $0.152$ & $0.084$ & $0.105$ & $0.100$ & $0.012$ & $0.037$ \\
 & neutral & Probabilistic\_Methods & $0.152$ & $-0.016$ & $-0.015$ & $-0.015$ & $-0.013$ & $-0.017$ \\
 & seed\_bias & Probabilistic\_Methods & $0.152$ & $0.139$ & $0.164$ & $0.159$ & $0.047$ & $0.094$ \\
email & diff\_act & d1 & $0.063$ & $0.001$ & $0.012$ & $0.002$ & $-0.011$ & $0.001$ \\
 & neutral & d1 & $0.063$ & $0.000$ & $0.004$ & $0.000$ & $0.007$ & $-0.001$ \\
 & seed\_bias & d1 & $0.063$ & $-0.001$ & $0.000$ & $0.000$ & $-0.024$ & $-0.001$ \\
hamster & diff\_act & Dwarf & $0.222$ & $0.024$ & $0.033$ & $0.030$ & $-0.001$ & $0.009$ \\
 & neutral & Dwarf & $0.222$ & $-0.002$ & $-0.001$ & $-0.001$ & $0.002$ & $-0.001$ \\
 & seed\_bias & Dwarf & $0.222$ & $0.013$ & $0.010$ & $0.012$ & $-0.001$ & $0.008$ \\
lastfm & diff\_act & c0 & $0.144$ & $0.381$ & $0.395$ & $0.394$ & $0.048$ & $0.083$ \\
 & neutral & c0 & $0.144$ & $0.054$ & $0.030$ & $0.031$ & $0.006$ & $0.018$ \\
 & seed\_bias & c0 & $0.144$ & $0.506$ & $0.518$ & $0.517$ & $0.132$ & $0.187$ \\
polblogs & diff\_act & left & $0.480$ & $0.047$ & $0.208$ & $0.108$ & $-0.140$ & $0.067$ \\
 & neutral & left & $0.480$ & $-0.009$ & $0.064$ & $0.022$ & $0.049$ & $0.020$ \\
 & seed\_bias & left & $0.480$ & $0.016$ & $0.133$ & $0.064$ & $-0.111$ & $0.051$ \\
twitch\_DE & diff\_act & partner & $0.063$ & $0.206$ & $-0.005$ & $0.007$ & $0.001$ & $0.008$ \\
 & neutral & partner & $0.063$ & $0.210$ & $-0.003$ & $0.009$ & $-0.002$ & $0.005$ \\
 & seed\_bias & partner & $0.063$ & $0.214$ & $-0.004$ & $0.009$ & $-0.001$ & $0.006$ \\
twitch\_PTBR & diff\_act & partner & $0.146$ & $0.125$ & $-0.048$ & $0.015$ & $-0.036$ & $0.013$ \\
 & neutral & partner & $0.146$ & $0.126$ & $-0.047$ & $0.016$ & $-0.042$ & $0.010$ \\
 & seed\_bias & partner & $0.146$ & $0.127$ & $-0.048$ & $0.016$ & $-0.042$ & $0.010$ \\
\bottomrule
\end{tabular}
\end{table}

%% file: tables/tab_5_1_seed_weights.tex
\begin{table}[t]
\centering
\caption{Accuracy of the seeded weights as the fit delivers them, on the two metrics of Tables~\ref{tab:ss-weights} and~\ref{tab:ss-meandeg}. The RMS log ratio compares the fitted combined inclusion probability $\pi = \pi^S + (1 - \pi^S)\pi^{R\prime}$ to the population's Monte Carlo truth, taken as the median over fits; the mean-degree column is the absolute relative error of the estimated mean degree, taken as the mean over fits. Columns are the number of seeds in a sample of $n = 400$, and each cell is 400 fits averaged over the two seed designs. Evaluated at the true parameters rather than the fitted ones, the same construction has a bias of at most $2.4 \times 10^{-4}$ across all 60 cells.}
\label{tab:seed-weights-fitted}
\footnotesize\setlength{\tabcolsep}{3pt}
\begin{tabular}{r rrr rrr rrr rrr}
\toprule
& \multicolumn{6}{c}{RMS log ratio} & \multicolumn{6}{c}{mean-degree $|$rel.\ error$|$} \\ \cmidrule(lr){2-7}\cmidrule(lr){8-13}
& \multicolumn{3}{c}{light} & \multicolumn{3}{c}{heavy} & \multicolumn{3}{c}{light} & \multicolumn{3}{c}{heavy} \\ \cmidrule(lr){2-4}\cmidrule(lr){5-7} \cmidrule(lr){8-10}\cmidrule(lr){11-13}
$n/N$ & 20 & 40 & 100 & 20 & 40 & 100 & 20 & 40 & 100 & 20 & 40 & 100 \\
\midrule
$0.020$ & $0.042$ & $0.035$ & $0.031$ & $0.064$ & $0.053$ & $0.047$ & $0.013$ & $0.013$ & $0.013$ & $0.039$ & $0.037$ & $0.038$ \\
$0.100$ & $0.039$ & $0.037$ & $0.030$ & $0.057$ & $0.050$ & $0.045$ & $0.012$ & $0.013$ & $0.012$ & $0.034$ & $0.033$ & $0.034$ \\
$0.250$ & $0.037$ & $0.032$ & $0.027$ & $0.048$ & $0.045$ & $0.041$ & $0.011$ & $0.011$ & $0.011$ & $0.027$ & $0.030$ & $0.028$ \\
$0.500$ & $0.037$ & $0.033$ & $0.026$ & $0.037$ & $0.036$ & $0.043$ & $0.009$ & $0.009$ & $0.009$ & $0.017$ & $0.017$ & $0.017$ \\
$0.800$ & $0.023$ & $0.023$ & $0.022$ & $0.028$ & $0.032$ & $0.051$ & $0.005$ & $0.005$ & $0.006$ & $0.007$ & $0.007$ & $0.008$ \\
\bottomrule
\end{tabular}
\end{table}

%% file: tables/tab_5_3_seed_bias.tex
\begin{table}[t]
\centering
\caption{Bias and precision of the estimator under a declared probability seed design and under a convenience treatment of the same seeds, against the seed fraction. Each row is 5{,}000 simulations at $n = 360$, with both estimators fit to the identical samples. Bias is the mean estimate minus the true prevalence of $0.6$. SD is the standard deviation of the estimate across simulations, and the SD ratio is the convenience SD over the declared one.}
\label{tab:seed-bias}
\small
\begin{tabular}{l rr rr rr r}
\toprule
& & & \multicolumn{2}{c}{declared} & \multicolumn{2}{c}{convenience} & \\ \cmidrule(lr){4-5}\cmidrule(lr){6-7}
degrees & seeds & seed frac. & bias & SD & bias & SD & SD ratio \\
\midrule
heavy & 20 & $0.056$ & $0.002$ & $0.051$ & $0.001$ & $0.055$ & $1.065$ \\
 & 40 & $0.111$ & $0.002$ & $0.050$ & $0.001$ & $0.056$ & $1.131$ \\
 & 60 & $0.167$ & $0.002$ & $0.046$ & $0.000$ & $0.056$ & $1.214$ \\
 & 90 & $0.250$ & $0.001$ & $0.044$ & $0.000$ & $0.060$ & $1.360$ \\
light & 20 & $0.056$ & $0.002$ & $0.046$ & $0.001$ & $0.051$ & $1.086$ \\
 & 40 & $0.111$ & $0.000$ & $0.044$ & $-0.001$ & $0.052$ & $1.168$ \\
 & 60 & $0.167$ & $0.001$ & $0.042$ & $-0.001$ & $0.053$ & $1.255$ \\
 & 90 & $0.250$ & $0.001$ & $0.040$ & $0.001$ & $0.057$ & $1.425$ \\
\bottomrule
\end{tabular}
\end{table}